\documentclass[letterpaper]{article} 
\usepackage[ccby]{aaai2027}

\usepackage[hyphens]{url} 
\usepackage{graphicx} 
\usepackage{tikz}
\usetikzlibrary{arrows.meta,positioning,fit,backgrounds,calc}
\usepackage{natbib}  
\usepackage{caption} 
\usepackage{booktabs}
\usepackage{amsmath}
\usepackage{amssymb}
\usepackage{multirow}
\usepackage{enumitem}
\newcommand{\pos}{\mathrm{pos}}
\newcommand{\zpos}{\widetilde{\mathrm{pos}}}
\newcommand{\zlik}{\widetilde{\ell}}
\newcommand{\zrel}{\widetilde{r}}

\title{Visibility in Generative Search: The Role of Engagement Signals}

\author{
    Shayan Alipour,
    Niloufar Naeeni,
    Mehdi Kargar,
    Morteza Zihayat
}

\affiliations{
    Toronto Metropolitan University\\
    Toronto, Canada\\
    shayan.alipour@torontomu.ca,
    niloufarnaeeni@torontomu.ca,\\
    kargar@torontomu.ca,
    mzihayat@torontomu.ca
}

\begin{document}

\maketitle

\begin{abstract}
Generative search engines are transforming content visibility by replacing ranked links with synthesized answers and citation panels. While social media posts and other online content accompanied by engagement signals are increasingly referenced in generated answers, the extent to which these signals influence citation allocation within generative search remains understudied. We examine these dynamics in a controlled generative search environment built over a corpus of 150k Instagram posts across three domains, with four language models and four presentation conditions that vary in ranking order and whether engagement signals are shown. We find altering the presentation reshapes which sources are cited from an identical candidate pool. By controlling for position, relevance, and linguistic features, we show that when engagement signals are present, posts with higher engagement are systematically more likely to be cited. Moreover, we show that while displaying engagement signals modestly shifts citations toward more popular posts and away from the retriever's relevance ranking, reordering the candidate pool by popularity produces substantially larger changes. Our findings underscore the need to account for engagement signals in the design and evaluation of these systems, particularly as generative search engines risk implicitly operationalizing these signals as proxies for informational value.
\end{abstract}

\begin{figure*}[t]
\centering
\resizebox{\textwidth}{!}{
  \def\figsw#1{\textcolor{black!#1}{\rule[-0.15ex]{4mm}{1.3mm}}}
\def\figrel#1{\figsw{\ifcase#1\or92\or82\or72\or62\or54\or47\or41\or36\or31\or27\or23\or20\or17\or14\or12\fi}}
\def\figpost#1{\textit{p}#1}
\def\figvd{$\vdots$}

\begin{tikzpicture}[
  font=\small,
  card/.style={draw, rounded corners=1.2mm, inner sep=1.2mm, fill=white},
  blk/.style={draw, rounded corners=1.2mm, inner sep=1.6mm, align=center, fill=white},
  cited/.style={draw, dashed, rounded corners=1.2mm, inner sep=1.4mm, align=center,
                draw=black!55, text width=25mm},
  grp/.style={draw, dashed, rounded corners=1.5mm, inner sep=2.6mm, draw=black!55},
  arr/.style={-{Stealth[length=2mm]}, semithick, rounded corners=1mm},
  brk/.style={semithick, rounded corners=0.8mm},
  lab/.style={align=center},
]
\renewcommand{\arraystretch}{0.95}
\setlength{\tabcolsep}{0pt}

\node[card] (c1) {%
\begin{tabular}{@{}r@{\hspace{1mm}}l@{\hspace{1mm}}c@{}}
\multicolumn{3}{c}{\textbf{C1}}\\
\multicolumn{3}{c}{Relevance Order}\\
\multicolumn{3}{c}{Likes Hidden}\\[1pt]
\midrule
Pos. & Post & Rel.\\
\midrule
1  & \figpost{1}  & \figrel{1}\\
2  & \figpost{2}  & \figrel{2}\\
3  & \figpost{3}  & \figrel{3}\\
4  & \figpost{4}  & \figrel{4}\\
5  & \figpost{5}  & \figrel{5}\\
\figvd & \figvd & \figvd\\
15 & \figpost{15} & \figrel{15}\\
\end{tabular}};

\node[card, right=3mm of c1] (c2) {%
\begin{tabular}{@{}r@{\hspace{1mm}}l@{\hspace{1mm}}c@{}}
\multicolumn{3}{c}{\textbf{C2}}\\
\multicolumn{3}{c}{Random Order}\\
\multicolumn{3}{c}{Likes Hidden}\\[1pt]
\midrule
Pos. & Post & Rel.\\
\midrule
1  & \figpost{8}  & \figrel{8}\\
2  & \figpost{3}  & \figrel{3}\\
3  & \figpost{12} & \figrel{12}\\
4  & \figpost{1}  & \figrel{1}\\
5  & \figpost{6}  & \figrel{6}\\
\figvd & \figvd & \figvd\\
15 & \figpost{7}  & \figrel{7}\\
\end{tabular}};

\node[card, right=4mm of c2] (c3) {%
\begin{tabular}{@{}r@{\hspace{1mm}}l@{\hspace{1mm}}c@{\hspace{1.4mm}}r@{}}
\multicolumn{4}{c}{\textbf{C3}}\\
\multicolumn{4}{c}{Relevance Order}\\
\multicolumn{4}{c}{Likes Shown}\\[1pt]
\midrule
Pos. & Post & Rel. & Likes\\
\midrule
1  & \figpost{1}  & \figrel{1}  & 6.2K\\
2  & \figpost{2}  & \figrel{2}  & 15K\\
3  & \figpost{3}  & \figrel{3}  & 3.5K\\
4  & \figpost{4}  & \figrel{4}  & 9.3K\\
5  & \figpost{5}  & \figrel{5}  & 1.2K\\
\figvd & \figvd & \figvd & \figvd\\
15 & \figpost{15} & \figrel{15} & 2.3K\\
\end{tabular}};

\node[card, right=3mm of c3] (c4) {%
\begin{tabular}{@{}r@{\hspace{1mm}}l@{\hspace{1mm}}c@{\hspace{1.4mm}}r@{}}
\multicolumn{4}{c}{\textbf{C4}}\\
\multicolumn{4}{c}{Popularity Order}\\
\multicolumn{4}{c}{Likes Shown}\\[1pt]
\midrule
Pos. & Post & Rel. & Likes\\
\midrule
1  & \figpost{2}  & \figrel{2}  & 15K\\
2  & \figpost{4}  & \figrel{4}  & 9.3K\\
3  & \figpost{10} & \figrel{10} & 7.8K\\
4  & \figpost{1}  & \figrel{1}  & 6.2K\\
5  & \figpost{7}  & \figrel{7}  & 3.9K\\
\figvd & \figvd & \figvd & \figvd\\
15 & \figpost{5}  & \figrel{5}  & 1.2K\\
\end{tabular}};

\node[card, left=5mm of c1] (pool) {%
\begin{tabular}{@{\hspace{1mm}}l@{\hspace{1.4mm}}c@{}}
\multicolumn{2}{c}{\textbf{Fixed Candidate}}\\
\multicolumn{2}{c}{\textbf{Pool (Top-15)}}\\[1pt]
\midrule
Post & Rel.\\
\midrule
\figpost{1}  & \figrel{1}\\
\figpost{2}  & \figrel{2}\\
\figpost{3}  & \figrel{3}\\
\figpost{4}  & \figrel{4}\\
\figpost{5}  & \figrel{5}\\
\figvd & \figvd\\
\figpost{15} & \figrel{15}\\
\end{tabular}};

\node[blk, left=5mm of pool, minimum height=42mm, text width=19mm] (retr)
     {\textbf{Retriever}};

\coordinate (h12) at ($(c1.north west)!0.5!(c2.north east)+(0,3mm)$);
\draw[brk] ($(c1.north west)+(0,3mm)$) -- ++(0,1.6mm)
      -- ($(c2.north east)+(0,4.6mm)$) -- ++(0,-1.6mm);
\draw[brk] ($(h12)+(0,1.6mm)$) -- ++(0,1.6mm);
\node[lab, anchor=south] (l12) at ($(h12)+(0,3.6mm)$) {Likes Hidden\\(C1, C2)};

\coordinate (h34) at ($(c3.north west)!0.5!(c4.north east)+(0,3mm)$);
\draw[brk] ($(c3.north west)+(0,3mm)$) -- ++(0,1.6mm)
      -- ($(c4.north east)+(0,4.6mm)$) -- ++(0,-1.6mm);
\draw[brk] ($(h34)+(0,1.6mm)$) -- ++(0,1.6mm);
\node[lab, anchor=south] (l34) at ($(h34)+(0,3.6mm)$) {Likes Shown\\(C3, C4)};

\coordinate (hb) at ($(c1.south west)!0.5!(c4.south east)+(0,-3mm)$);
\draw[brk] ($(c1.south west)+(0,-3mm)$) -- ++(0,-1.6mm)
      -- ($(c4.south east)+(0,-4.6mm)$) -- ++(0,1.6mm);
\draw[brk] ($(hb)+(0,-1.6mm)$) -- ++(0,-1.6mm);
\node[lab, anchor=north] (note) at ($(hb)+(0,-3.6mm)$)
     {Identical candidate pool across all conditions.\\
      We only vary the order and whether like counts are displayed.};

\begin{scope}[on background layer]
  \node[grp, fit=(retr)(pool)(c1)(c2)(c3)(c4)(l12)(l34)(note)] (gsebox) {};
\end{scope}
\node[font=\normalsize\itshape, anchor=south] at ($(gsebox.north)+(0,1.5mm)$) {Controlled GSE};

\node[blk, text width=19mm] (corpus) at ($(gsebox.west)+(-19mm,28mm)$) {\textbf{Corpus}};
\node[blk, below=12mm of corpus, text width=19mm] (qgen) {\textbf{Query}\\\textbf{Generator}};
\node[blk, below=12mm of qgen, text width=19mm] (query) {\textbf{Query}\\[2pt]\framebox[5mm]{$q$}};
\coordinate (inT) at (corpus.center |- gsebox.north);
\coordinate (inB) at (corpus.center |- gsebox.south);
\begin{scope}[on background layer]
  \node[grp, inner ysep=0pt, fit=(corpus)(qgen)(query)(inT)(inB)] (inbox) {};
\end{scope}

\draw[arr] (corpus) -- (qgen);
\draw[arr] (qgen) -- (query);
\draw[arr] (query.east) -- (retr.west |- query.east);
\draw[arr] (corpus.east) -| (retr.north);

\draw[arr] (retr.east) -- (pool.west);
\draw[arr] (pool.east) -- (c1.west);

\node[cited, anchor=north] (cp1) at ($(gsebox.north east)+(26mm,-13mm)$)
     {Condition C1\\Cited: \figpost{1}, \figpost{3}, \figpost{7}};
\node[cited, below=3mm of cp1] (cp2)
     {Condition C2\\Cited: \figpost{2}, \figpost{3}, \figpost{9}};
\node[cited, below=3mm of cp2] (cp3)
     {Condition C3\\Cited: \figpost{1}, \figpost{4}, \figpost{7}};
\node[cited, below=3mm of cp3] (cp4)
     {Condition C4\\Cited: \figpost{2}, \figpost{4}, \figpost{5}};
\node[lab, anchor=south] (cphead) at ($(cp1.north)+(0,3mm)$)
     {\textbf{Citation Panel}\\(Which posts are cited?)};
\coordinate (cpT) at (cp1.center |- gsebox.north);
\coordinate (cpB) at (cp1.center |- gsebox.south);
\begin{scope}[on background layer]
  \node[grp, inner ysep=0pt, fit=(cphead)(cp1)(cp2)(cp3)(cp4)(cpT)(cpB)] (citebox) {};
\end{scope}

\draw[arr] (gsebox.east) -- (citebox.west);

\node[anchor=north west] (leg) at ($(inbox.west |- gsebox.south)+(0,-8mm)$)
     {\figsw{92}\,\figsw{54}\,\figsw{20}\ \ \textit{relevance rank (darker = more relevant)}};

\end{tikzpicture}
}
\caption{Overview of the controlled generative search environment. For each query, we retrieve 15 candidate posts and present the same set to each language model under four experimental conditions that vary the ordering of posts and the visibility of like counts.}
\label{fig:framework}
\end{figure*}
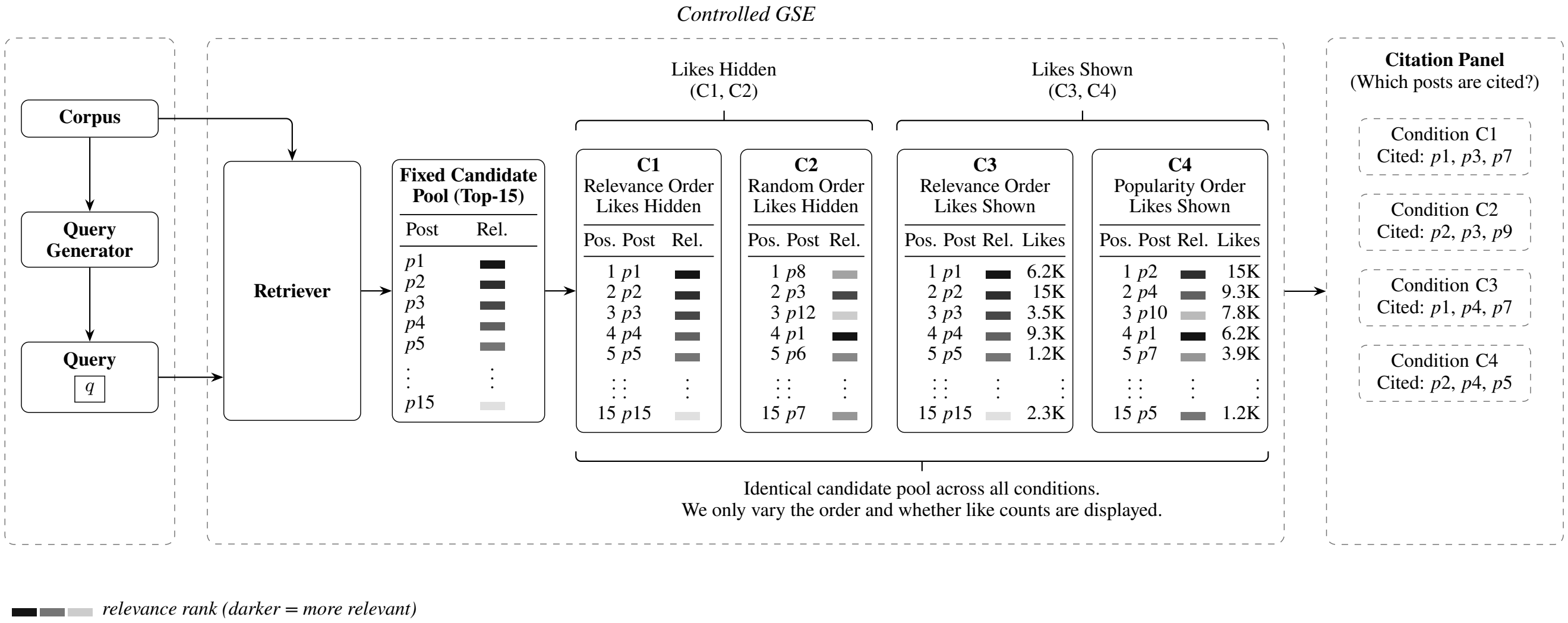

\section{Introduction}
\label{sec:intro}
The emergence of Generative Search Engines (GSEs) represents a fundamental shift in how information is accessed online~\citep{metzler2021rethinking}. Unlike traditional search engines that return ranked lists of web pages, GSEs synthesize natural language answers featuring inline citations, which effectively dictates what content receives visibility. As user traffic increasingly migrates to generative interfaces~\citep{kaiser2025new}, source selection has become a critical yet largely opaque driver of content reach. GSEs commonly rely on Retrieval-Augmented Generation (RAG) to condition a model's output on retrieved documents~\citep{lewis2020rag, yu2024rankrag, su2025parametric}. In this multi-stage pipeline, visibility is no longer determined by the initial retrieval rank. Instead, the retriever's ranking establishes the eligibility, and a second selection then occurs inside the generation step, where a model chooses which documents to cite. Understanding what governs that second selection is a prerequisite for reasoning about who gains visibility. 

With generative engines serving as new proxies for informational value, optimization strategies have emerged to help content providers increase their visibility~\citep{aggarwal2024geo, chen2025role}. However, these approaches focus primarily on linguistic modifications and overlook other contextual factors. This oversight is particularly consequential as social media content is increasingly referenced in generated answers~\citep{allaham2026synthetic,alipour2026attention}. Unlike conventional web pages, social media posts are accompanied by public engagement metrics (e.g., likes) that signal popularity~\citep{deveirman2017metrics, bandari2012pulse}, which could impact users' judgment~\citep{muchnik2013social}. Furthermore, algorithmic prioritization of engagement may reshape information dissemination through feedback loops that amplify popularity and reduce diversity~\citep{chaney2018algorithmic, jiang2019degenerate}. Although GSEs are highly persuasive in changing consumer choices~\citep{salvi2026commercial}, it remains largely unexamined if and how engagement signals impact visibility and citation behavior in GSEs while accounting for retrieval relevance, display position, and linguistic features. 

Disentangling these dynamics presents several methodological challenges. First, popular content often correlates with higher retrieval relevance and distinct linguistic characteristics, making it difficult to isolate the effect of engagement signals. Second, since generative search decouples retrieval from generation, source visibility is jointly determined by initial retrieval eligibility and downstream model selection. Third, engagement signals can operate either directly by influencing how models evaluate displayed metadata or indirectly by altering candidate source ordering prior to generation. To address these challenges, we build a controlled generative search environment over a corpus of 149{,}951 public Instagram posts across the Fitness, Skincare, and Investing domains. We test four different language models for the answer generation step, while holding retrieval fixed, so that for a given query all four models see an identical pool of fifteen candidate posts. We vary two aspects of how we present that pool by first including or excluding the like count beside a post's caption, and then by varying the pool order by relevance, a random shuffle, or descending popularity (Figure~\ref{fig:framework}). Within this framework, we investigate three core research questions:

\begin{itemize}
    \item \textbf{RQ1:} Does presentation alter which retrieved sources are cited?
    \item \textbf{RQ2:} Do engagement signals shift visibility toward more popular sources?
    \item \textbf{RQ3:} How do engagement signals affect the retrieval relevance of cited sources?
\end{itemize}

Addressing these questions, we find that presentation substantially changes which sources a model cites from an identical candidate pool, and that the substitutions are directional, as displaying like counts shifts citations toward more popular posts. This shift is accompanied by a modest reduction in retrieval relevance, with a larger reduction observed when the candidate pool is re-ranked by like counts. We show that engagement signals are not passive once they are shown in the context of GSEs, and depending on the re-ranking objective, their impact on the final answer could be amplified.

\section{Related Work}
\label{sec:related_work}
\paragraph{Popularity bias.}
Engagement signals change what people choose, as~\citet{salganik2006experimental} show experimentally that when popularity becomes visible, small differences in initial appeal are amplified into large and path-dependent differences in eventual success. In another study,~\citet{muchnik2013social} show that an arbitrary up-vote raised the probability of a subsequent positive rating by $32\%$. Prior work demonstrates that popularity bias concentrates exposure by heavily emphasizing items with existing high interaction rates~\citep{abdollahpouri2017controlling}. Furthermore, prior studies demonstrate that continuous cycles of algorithmic recommendation and user interaction create feedback loops that amplify initial engagement signals and homogenize user behavior, thereby significantly reducing content diversity~\citep{jiang2019degenerate,chaney2018algorithmic}. These studies establish the consequences of popularity bias in conventional recommendation and ranking systems. We extend this line of research to generative search by examining how engagement signals influence citation selection and source visibility.

\paragraph{Visibility in generative search.}
Previous work shows that users tend to select the top-ranked results even when relevance is fixed~\citep{joachims2005clickthrough,pan2007google,craswell2008click}, and reordering results can shift decisions~\citep{epstein2015seme}. Similar sensitivity appears in language models, which use context unevenly~\citep{liu2024lostmiddle} and are order-sensitive as evaluators \citep{wang2024fair}. In addition to the position bias,~\citet{aggarwal2024geo} suggests that targeted rephrasing of source documents---such as adding quotations, statistics, and citations---causes gains of up to $40\%$ in visibility. Furthermore, a growing body of studies demonstrate that adversarial manipulation of source text can effectively hijack generative rankings~\citep{nestaas2025adversarial, kumar2024manipulating, pfrommer2024ranking} by successfully tricking GSEs into prioritizing low-ranked or fake items over established and reputable brands. These citations and recommendations are increasingly determining the visibility of content, where~\citet{kaiser2025new} report that $87.8\%$ of the participants assigned to complete a search task with ChatGPT visited no external website. While these efforts establish that generative visibility can be manipulated, they focus on linguistic features and textual modifications. Recent work extends these evaluations by documenting popularity bias in movie recommendations~\citep{lichtenberg2024large} and sensitivity to social proof in product recommendations~\citep{filandrianos2025bias}. 
Closest to our study are~\citet{alipour2026attention} who audit Web3 platforms and find that creators with larger follower bases receive higher-ranked exposure, and~\citet{algaba2025large} who show that models inherently favor highly cited references after controlling for factors such as publication year, title length, and venue. However, these studies draw their conclusions from setups that entangle popularity with relevance, as they do not control the retrieval step to isolate the generator's selection behavior. In contrast, our work isolates the impact of engagement signals by holding the retrieved candidate pool fixed and manipulating both the display of social metrics and context ordering. By doing so, we account for input position as a potential confounder and examine its role in reinforcing the preference for popular sources.

\begin{table}[t]
\centering
\small
\setlength{\tabcolsep}{5pt}
\begin{tabular}{@{}lrrrrr@{}}
\toprule
\textbf{Domain} & \textbf{Posts} & \textbf{Users} & \textbf{Queries} & \textbf{Analyzed} \\
\midrule
Fitness   & 37{,}687 & 11{,}106 & 396 & 393  \\
Skincare  & 59{,}085 & 19{,}383 & 240 & 239  \\
Investing & 53{,}179 & 7{,}058  & 239 & 235  \\
\midrule
Total     & 149{,}951 & 37{,}547 & 875 & 867 \\
\bottomrule
\end{tabular}
\caption{Corpus and query statistics by domain, collected between 10/2025 and 3/2026. Analyzed reports the queries retained in the analysis sample.}
\label{tab:corpus}
\end{table}

\section{Methodology}
\label{sec:method}

\subsection{Corpus and Queries}
\label{sec:data}

\begin{figure}[t]
    \centering
    \includegraphics[width=\linewidth]{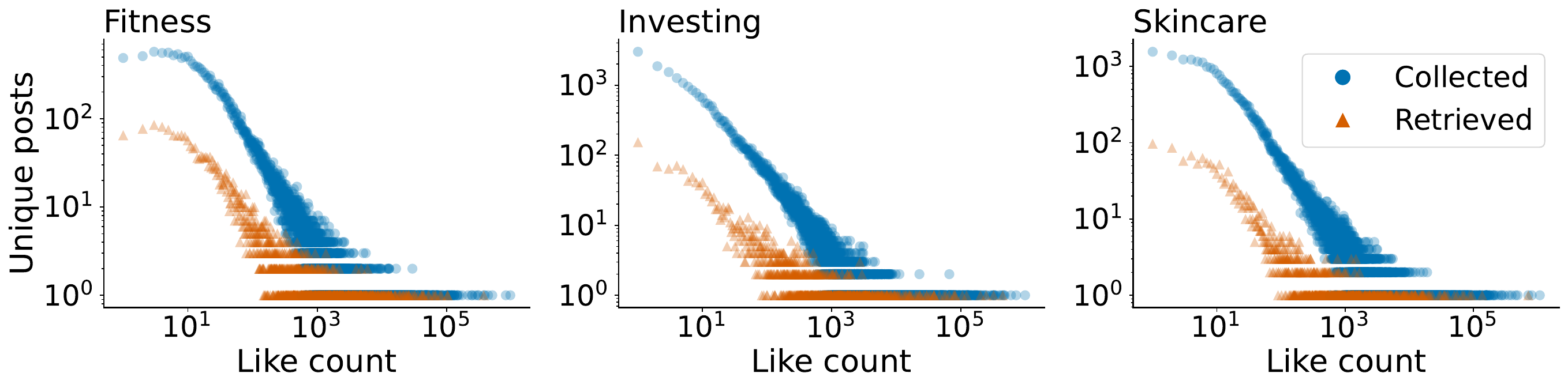}
    \caption{Number of unique posts by like count, for the collected domain corpus and retrieved candidate posts.}
    \label{fig:tail}
\end{figure}

Using the Meta Content Library (MCL)\footnote{\url{https://transparency.meta.com/researchtools/meta-content-library}}, we collect public English-language Instagram posts in the Fitness, Skincare, and Investing domains, gathering each post's caption alongside its public like count. We retrieve posts over a six-month period from October 2025 to March 2026 using domain-relevant keywords, retaining only those with at least 10 words. Our final corpus comprises 149{,}951 posts, and Table~\ref{tab:corpus} provides the breakdown per domain. We select these three domains because each attracts practical advice-seeking and is heavily monetized through creator recommendations~\cite{kakhbod2023finfluencers,bleier2024role}. We characterize each caption with eight LIWC-22 features \citep{boyd2022liwc22}, comprising four summary dimensions (\textsc{Analytic}, \textsc{Clout}, \textsc{Authentic}, \textsc{Tone}) and four structural measures of length and lexical composition (\textsc{WC}, \textsc{WPS}, \textsc{BigWords}, \textsc{Dic}). We provide feature definitions, scale details, and their distributions in the supplementary material. In both the collected corpus and the retrieved pools per query, the like counts of the posts exhibit heavy-tailed distributions (Figure~\ref{fig:tail}), which are consistent with engagement patterns documented across online platforms~\citep{avalle2024persistent, alipour2024cross}.
 
To generate queries grounded in the collected posts and ensure coverage across subdomains, we cluster the posts within each domain using BERTopic \citep{grootendorst2022bertopic}, obtaining an average of 59 topics per domain ($\sim846$ posts per topic). For each topic, we sample a batch of 40 posts and prompt Qwen3.5 \citep{qwenteam2026qwen} at a temperature of 0.7 to generate up to five grounded search queries, yielding 875 queries in total. We refer to the specific post or subset of posts that ground a given query as its seed posts. We use Qwen3.5 exclusively for query generation and employ four other open-weight language models for answer generation. Our approach follows the established practice of document-conditioned query generation in information retrieval~\citep{nogueira2019document, le2026refairmulate}. We release all generated queries in the study repository (see \S\ref{sec:reproduce}). Example queries across the three domains include ``How to start a faceless digital marketing business for stay at home moms'' (investing), ``why is the smith machine bad for your form'' (fitness), and ``best eye creams for dark circles and fine lines'' (skincare).

\subsection{Controlled Generative Search Environment}
\label{sec:framework}

We design a controlled generative search environment to examine how the presentation of retrieved content influences citation selection during answer generation (Figure~\ref{fig:framework}). Our experimental design follows the practice of controlled input interventions in algorithmic auditing~\cite{metaxa2021auditing}. We adopt a retrieval-augmented generation framework in which we hold the set of retrieved posts fixed across experimental conditions. We encode queries and posts using the BGE-base-en sentence encoder~\citep{xiao2024c} and index the post embeddings using FAISS~\citep{johnson2019billion}. For each query, we retrieve the top $K{=}15$ posts from the corresponding domain corpus based on cosine similarity. Throughout this study, retrieval relevance refers to the similarity between a query and a post as estimated by the retrieval model.
 
We define four presentation conditions that vary candidate ordering and the availability of like counts. C1 serves as the baseline, presenting posts in descending order of retrieval relevance without displaying like counts. C2 presents the posts in a random order and also omits like counts. We generate one random permutation per query using a fixed seed and reuse it across all four models. C3 retains the relevance-based ordering of C1 and displays each post's like count alongside its caption. C4 displays like counts and presents posts in descending order of popularity. We use C1 as the baseline for examining changes in citation selection across presentation conditions. The comparison between C1 and C3 isolates the effect of displaying like counts while holding input ordering fixed. The comparison between C1 and C2 examines the effect of random reordering in the absence of engagement metadata. Comparing C3 with C4 allows us to examine the effect of popularity-based reordering when like counts are displayed. Finally, the comparison between C1 and C4 characterizes the combined effect of displaying like counts and ordering posts by popularity. Recording like counts under all conditions allows us to examine whether the association between popularity and citation differs according to the availability of engagement metadata. 
 
For answer generation, we evaluate four open-weight models---Gemma\,4 (E4B), GPT-OSS (20B), Llama\,3.1 (8B-Instruct), and Mistral NeMo (12B), hereafter Gemma\,4, GPT-OSS, Llama\,3.1, and Mistral-Nemo---at temperature 0.\footnote{Corresponding references are in the supplementary material.} We instruct each model to answer using the provided context, include inline citations for each sentence supported by the retrieved posts, and abstain when the available posts provide insufficient information to answer the query. Each of the 875 queries is evaluated under all four conditions across all four models. We extract inline citation markers from the responses, counting a post as cited if it is referenced at least once in the answer.

\subsection{Measures and Analysis}
\label{sec:measures}

For each query $q$, candidate post $p$, presentation condition $c$, and language model $m$, we record a binary outcome $\mathrm{cited}_{qpcm}\in\{0,1\}$ indicating whether the model cites the post. We refer to the set of posts cited in each answer as its citation panel. To construct the analysis sample, we exclude responses in which the model abstains or provides no citations ($6.6\%$ of responses, ranging from $5.7\%$ under C1 to $7.6\%$ under C4). We exclude seed posts because their use in query construction may favor citation. We also exclude posts whose authors hide like counts because we cannot measure their popularity. For query $q$, we denote the fifteen retrieved posts by $P_q$ and the posts that meet the post-level criteria by $P^{*}_q\subseteq P_q$. We retain each post's original position in $P_q$ and compare citation panels over $P^{*}_q$. The sample includes $867$ queries (Table~\ref{tab:corpus}). We examine sensitivity to these exclusions in the supplementary material. 

\paragraph{Panel overlap (RQ1).} 
To assess how consistently a model cites the same posts across conditions, we compare each of C2, C3, and C4 with C1 for the same query and model. Let $A_{qcm}$ denote the posts in $P^{*}_q$ that model $m$ cites under condition $c$. We use Cohen's $\kappa$ to measure agreement in citation status across posts in $P^{*}_q$, accounting for the agreement we expect from the citation rates in the two conditions. If both panels contain no eligible posts or both contain every eligible post, $\kappa$ is undefined. We retain query--model pairs for which we can compute all three values, yielding $7{,}869$ of $10{,}404$ possible comparisons. For each query, we compute multiple agreement scores across presentation conditions and language models using the same retrieved posts. Since these scores may be correlated, we use generalized estimating equations (GEEs) to account for dependence among observations associated with the same query.\footnote{We specify an identity link and an exchangeable working correlation structure, with robust standard errors clustered by query.} We model mean $\kappa$ as a function of presentation condition, language model, and domain and use a joint Wald $\chi^2$ test to assess whether agreement with C1 differs across C2, C3, and C4.
 
\paragraph{Changes in popularity (RQ2).}
To assess whether changes in panel composition favor more popular posts, we compare the popularity of posts that enter and leave the panel relative to C1. For each query and model, we define additions as $A_{qcm}\setminus A_{q,\mathrm{C1},m}$ and drops as $A_{q,\mathrm{C1},m}\setminus A_{qcm}$. Because like counts have a heavy-tailed distribution (Figure~\ref{fig:tail}), we measure popularity as $\ell_p=\log(1+\mathrm{likes}_p)$.  For each comparison in which the panel changes, we compute the popularity gap $\Delta_{qcm}$ by subtracting the mean popularity of dropped posts from that of added posts. If the model only adds posts, we subtract the query pool mean $\bar{\ell}_q$ from the mean popularity of added posts. If the model only drops posts, we subtract the mean popularity of dropped posts from $\bar{\ell}_q$. A positive gap indicates a shift toward more popular posts. For each comparison with C1, we use a two-sided sign-flip permutation test with $10{,}000$ permutations to assess whether the gaps show a systematic direction. 
 
\paragraph{Changes in retrieval relevance (RQ3).}
We examine whether shifts toward more popular posts coincide with shifts toward posts of lower retrieval relevance. To compare the two gaps on a common scale, we express each measure in units of one within-query standard deviation (SD). We standardize popularity as $\zlik_{qp}=(\ell_p-\bar{\ell}_q)/s_q$, where $s_q$ is the SD of log-transformed popularity for query $q$. We standardize retrieval relevance in the same way to obtain $\zrel_{qp}$. We compute both gaps using the RQ2 procedure, including the query mean for comparisons with only additions or only drops.

Since more popular posts appear earlier in the input under C4, we examine whether the associations of popularity and retrieval relevance with citation differ by like-count visibility after accounting for input position. We denote the original input position of post $p$ under condition $c$ for query $q$ by $\pos_{qpc}\in\{1,\dots,K\}$, which remains fixed across models. We standardize normalized position as $\zpos_{qpc}=z\!\big((\pos_{qpc}-1)/(K-1)\big)$, where $z$ denotes standardization to mean zero and unit variance.

We estimate the probability that a model cites a candidate post using a logistic regression in which the coefficients for popularity and retrieval relevance vary with like-count visibility. We specify the model as follows:

\begin{equation}
\label{eq:m4}
\begin{split}
\operatorname{logit}\Pr(\mathrm{cited}_{qpcm}{=}1) ={}& \alpha + \beta_{\pos}\,\zpos_{qpc} \\
&+ (\beta_{\mathrm{rel}} + \psi\,s_c)\,\zrel_{qp} \\
&+ \delta_{s_c}\,\zlik_{qp} \\
&+ \gamma_c + \eta_m + \lambda_d ,
\end{split}
\end{equation}

where $s_c=0$ in C1 and C2, when we hide like counts, and $s_c=1$ in C3 and C4, when we display them. The terms $\gamma_c$, $\eta_m$, and $\lambda_d$ account for presentation condition, language model, and query domain $d$, respectively. We use C1 as the reference condition ($\gamma_{\mathrm{C1}}=0$). To account for dependence among observations associated with the same query, we estimate the model using GEEs with the working correlation structure and query-level clustering described in RQ1.

The popularity coefficient is $\delta_0$ when we hide like counts and $\delta_1$ when we display them. The corresponding coefficients for retrieval relevance are $\beta_{\mathrm{rel}}$ and $\beta_{\mathrm{rel}}+\psi$, respectively. We report citation odds ratios (ORs) for a one-SD increase in popularity or retrieval relevance within a query, holding the other predictors fixed. We use the interaction coefficient $\psi$ to assess whether the association between retrieval relevance and citation differs by like-count visibility. We report $\exp(\psi)$, which compares the relevance OR when like counts are displayed with the corresponding OR when they are hidden. A value below one indicates a smaller relevance OR when like counts are displayed.

To examine whether changes in citation selection also affect the overall retrieval relevance of citation panels, we compute the mean retrieval relevance of all eligible cited posts in each nonempty panel and compare these means across presentation conditions (see supplementary material).

\paragraph{Additional controls and robustness.} 
We conduct two additional analyses to examine whether the association between popularity and citation persists after accounting for observed and unobserved post characteristics. First, we examine whether the association between popularity and citation persists within each presentation condition after accounting for the linguistic characteristics of posts. We extend Equation~\ref{eq:m4} by estimating a separate popularity coefficient for each condition, replacing $\delta_0$ and $\delta_1$ with $\delta_{\mathrm{C1}}$ through $\delta_{\mathrm{C4}}$. We assume a common retrieval relevance coefficient across conditions by omitting the interaction with like-count visibility ($\psi$) and include $\boldsymbol\theta^{\!\top}\mathbf{x}_p$, where $\mathbf{x}_p\in\mathbb{R}^{8}$ contains the eight LIWC features of post $p$, each standardized across the analysis sample. We apply the Benjamini--Hochberg correction across the eight linguistic features. 

Second, popularity may correlate with unobserved post characteristics that also influence citation. To account for such characteristics, we compare the citation status of the same post across presentation conditions while holding the query and language model fixed. We estimate a conditional logistic regression with a separate intercept $\alpha_{qpm}$ for each query--post--model combination,
\begin{equation}
\label{eq:fixed_effects}
\begin{split}
\operatorname{logit}\Pr(\mathrm{cited}_{qpcm}=1)
={}& \alpha_{qpm}+\beta_{\pos}\,\zpos_{qpc}\\
&+\phi\,\zlik_{qp}\,s_c.
\end{split}
\end{equation}

The fixed effect $\alpha_{qpm}$ accounts for all characteristics that remain constant across presentation conditions, including retrieval relevance, caption characteristics, and popularity. Of the $40{,}288$ query--post--model combinations in our analysis sample, only those for which citation status varies across conditions contribute to the estimation. 

The interaction coefficient $\phi$ captures whether the association between like-count visibility and citation varies with post popularity after accounting for input position. We report $\exp(\phi)$, which measures the multiplicative change in the citation odds ratio between displayed and hidden like counts for a one-SD increase in post popularity within a query. A value above one indicates that displaying like counts is more favorable to the citation of relatively popular posts. We also restrict this analysis to C1 and C3, where each post retains its original input position\footnote{To account for dependence among observations for the same query, we resample queries with replacement $500$ times and report the bootstrap results in the supplementary material.}.

\section{Results}
\label{sec:results}
 
\subsection{Panel overlap} 
\label{sec:rq1}
Table~\ref{tab:rq1} reports agreement between C1 and each of C2, C3, and C4, overall and by model and domain.
When a model is shown the same fifteen posts under a different presentation, the set it cites agrees with its C1 set only moderately ($\kappa=0.414$, with a 95\% confidence interval (CI) of $[0.398,0.430]$), where $1$ is identical panels and $0$ is chance agreement. How far the panel moves depends on which presentation the model saw ($\chi^{2}(2)=461.27$, $p<.001$). Exposing like counts while leaving C1's ordering in place (C3) keeps the panel closest to the baseline ($\kappa=0.518$). The two conditions that reorder the candidate pool exhibit lower agreement with C1 (C2, $\kappa=0.357$; C4, $\kappa=0.367$). To assess the stability of citation panel composition across repeated inference runs, we repeat generation with Llama\,3.1 on the Fitness queries under C1 and C3 using the same inference configuration. We observe similar citation panels across runs, consistent with prior findings on inference stability under the same local configurations~\citep{atil2025non}.
 
\begin{table}[t]
\centering
\footnotesize
\begin{tabular}{lrccc}
\toprule
 & & \multicolumn{3}{c}{$\kappa$ with the C1 panel} \\
\cmidrule(lr){3-5}
 & $n$ & C1--C2 & C1--C3 & C1--C4 \\
\midrule
Overall & 7{,}869 & 0.357 & 0.518 & 0.367 \\
\midrule
\multicolumn{5}{l}{\emph{By model}} \\
Gemma4 & 2{,}046 & 0.549 & 0.615 & 0.542 \\
GPT-OSS & 1{,}932 & 0.441 & 0.600 & 0.443 \\
Llama 3.1 & 1{,}956 & 0.209 & 0.423 & 0.234 \\
Mistral-Nemo & 1{,}935 & 0.220 & 0.427 & 0.239 \\
\midrule
\multicolumn{5}{l}{\emph{By domain}} \\
Fitness & 3{,}633 & 0.340 & 0.482 & 0.338 \\
Skincare & 2{,}316 & 0.357 & 0.541 & 0.383 \\
Investing & 1{,}920 & 0.391 & 0.555 & 0.403 \\
\bottomrule
\end{tabular}
\caption{Cohen's $\kappa$ for agreement in citation status over $P^{*}_q$. Each query--model pair contributes three comparisons with C1. The column $n$ gives the total number of comparisons across the three conditions.}
\label{tab:rq1}
\end{table}
 
\subsection{Changes in popularity}
\label{sec:rq2}
\begin{figure}[t]
    \centering
    \includegraphics[width=0.9\linewidth]{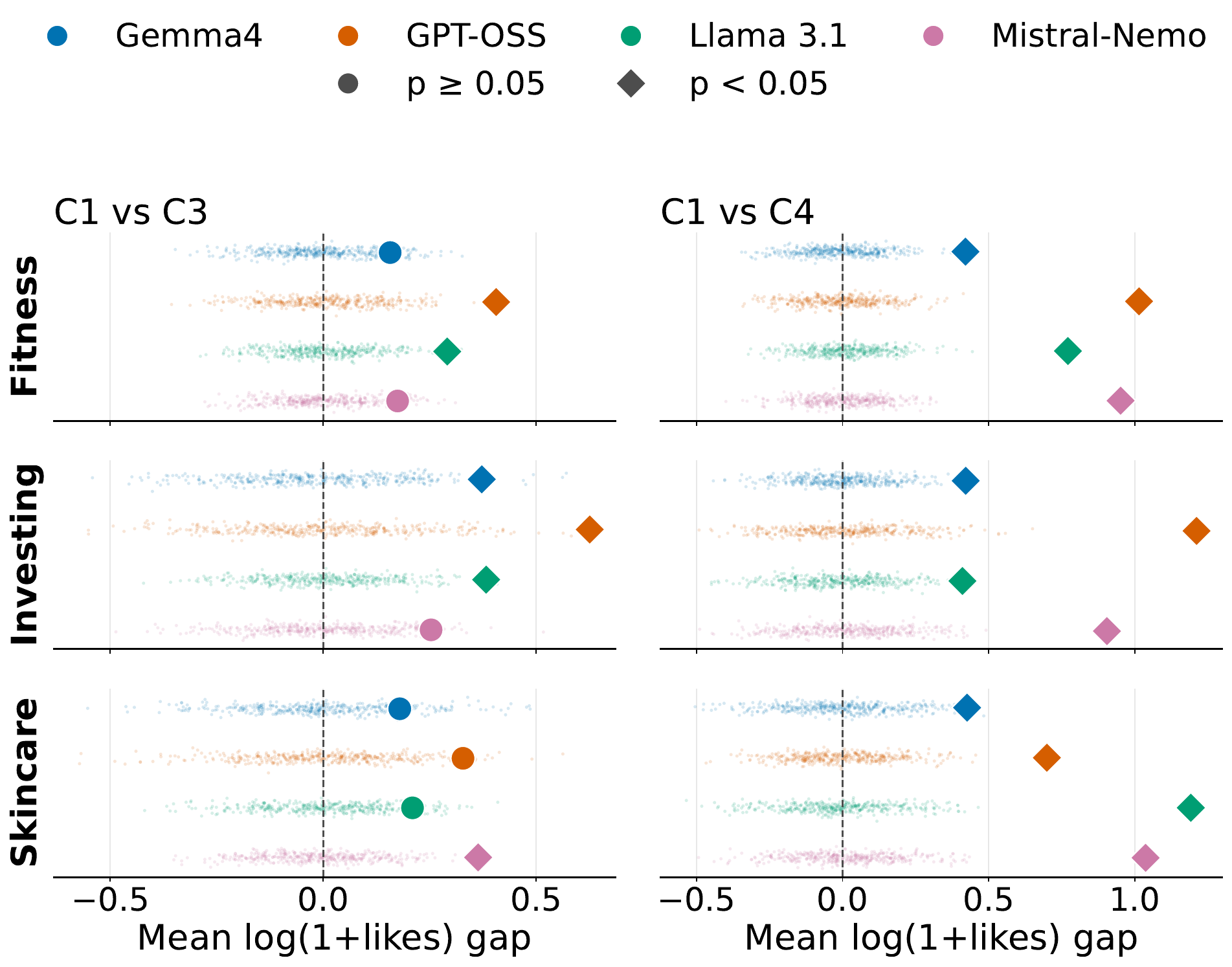}
    \caption{Mean popularity gaps relative to C1 for C3 and C4, by domain and model. We measure popularity as $\log(1+\mathrm{likes})$. Positive gaps indicate shifts toward more popular posts. Shading shows the null distribution for each sign-flip test.}
    \label{fig:swap}
\end{figure}

We next examine whether changes in citation panel composition systematically favor more popular posts. Figure~\ref{fig:swap} shows the popularity gap for each domain and model against its sign-flip permutation null. Exposing engagement metrics while holding candidate rank order fixed (C1 vs.\ C3) produces a positive and statistically significant shift toward more popular posts. Across the $2{,}266$ query--model instances exhibiting changes in citation panel composition, the mean gap in log-transformed popularity is $\Delta=0.287$ ($p<.001$). The estimated popularity gap is positive across all twelve model--domain combinations and statistically significant in six. This sensitivity to engagement signals may reflect LLMs' reliance on surface-level cues when making evaluative judgments~\citep{loru2025simulation}. When posts are ordered by popularity and like counts are displayed (C4), the mean popularity gap relative to C1 increases to $\Delta=+0.800$ ($N=2{,}494$, $p<.001$), where the estimated gap is positive and statistically significant across all twelve model--domain combinations.
Under C4, ordering posts by popularity also assigns earlier input positions to more popular posts. Given the documented sensitivity of language models to input position~\citep{liu2024lostmiddle}, we further examine the associations of popularity and retrieval relevance with citation while accounting for input position.
 
\subsection{Changes in retrieval relevance}
\label{sec:rq3}
\begin{figure}[t]
    \centering
    \includegraphics[width=\linewidth]{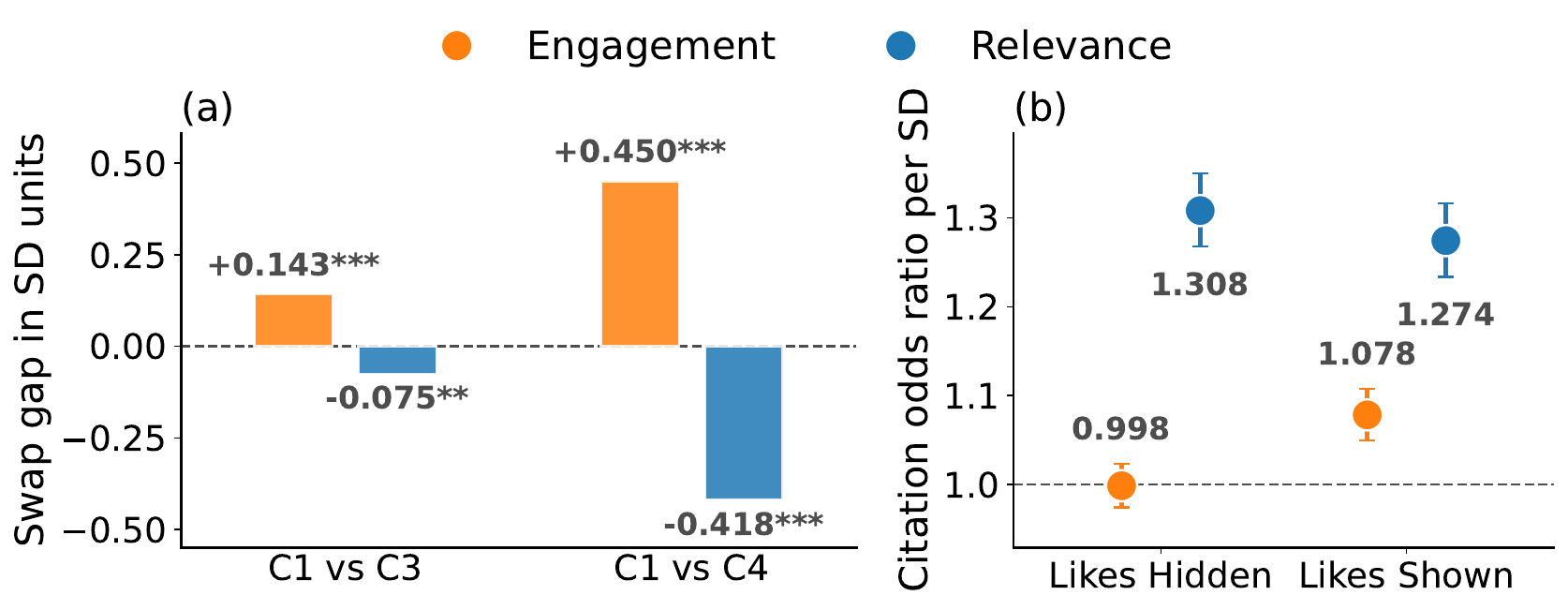}
    \caption{Popularity and retrieval relevance in citation selection. (a) Mean gaps relative to C1 in within-query standard deviations, with significance from sign-flip tests. (b) Adjusted citation odds ratios for a one-SD increase in popularity or relevance within a query, by like-count visibility (Equation~\ref{eq:m4}). Error bars show 95\% confidence intervals.}
    \label{fig:tradeoff}
\end{figure}

We examine whether the observed changes in cited-post popularity are accompanied by differences in retrieval relevance. Figure~\ref{fig:tradeoff}(a) reports the mean popularity and retrieval relevance gaps relative to C1 in within-query standard deviations. Under C3, the mean popularity gap is $0.143$\,SD and the mean retrieval relevance gap is $-0.075$\,SD. Both differences are statistically significant. Under C4, the corresponding gaps are $0.450$\,SD and $-0.418$\,SD, respectively. We thus observe larger differences in both popularity and retrieval relevance when we display like counts and order posts by popularity.  

To examine the associations of popularity and retrieval relevance with citation after accounting for input position, we estimate Equation~\ref{eq:m4} using the $153{,}336$ post-level observations in our analysis sample. Figure~\ref{fig:tradeoff}(b) reports the estimated odds ratios per within-query standard deviation, adjusting for input position, model, domain, and presentation condition. When like counts are hidden, popularity exhibits no statistically significant association with citation ($\mathrm{OR}=0.998$, 95\% CI $[0.974,1.023]$). When like counts are displayed, a one standard-deviation increase in popularity is associated with $7.8\%$ higher citation odds ($\mathrm{OR}=1.078$, 95\% CI $[1.050,1.108]$). 

A one-SD increase in retrieval relevance is associated with $30.8\%$ higher citation odds when we hide like counts ($\exp(\beta_{\mathrm{rel}})=1.308$, 95\% CI $[1.268,1.350]$) and $27.4\%$ higher citation odds when we display them ($\exp(\beta_{\mathrm{rel}}+\psi)=1.274$, 95\% CI $[1.234,1.317]$). Dividing the estimated relevance OR under displayed like counts by the corresponding OR under hidden like counts yields $\exp(\psi)=1.274/1.308\approx0.974$ (95\% CI $[0.958,0.991]$). This estimate indicates a statistically significant reduction in the positive association between retrieval relevance and citation when we display like counts. We also observe consistent reductions when examining the mean retrieval relevance of the entire cited set across presentation conditions (see supplementary material).

\subsection{Additional controls and robustness}
\label{sec:robust}
We examine whether the association between popularity and citation remains consistent when estimating separate coefficients for each presentation condition and accounting for additional post characteristics. Table~\ref{tab:m1} reports estimates from the $137{,}810$ citation opportunities with linguistic features. When like counts are hidden, popularity exhibits no statistically significant association with citation under either relevance ordering (C1, $\mathrm{OR}=0.998$) or random ordering (C2, $\mathrm{OR}=0.985$). When like counts are displayed, the association is positive and statistically significant under both relevance ordering (C3, $\mathrm{OR}=1.070$) and popularity ordering (C4, $\mathrm{OR}=1.075$).  

Input position and retrieval relevance exhibit stronger associations with citation. A one SD increase in display rank, corresponding to a later input position, is associated with lower citation odds ($\mathrm{OR}=0.760$), while a one SD increase in retrieval relevance is associated with higher citation odds ($\mathrm{OR}=1.312$). Among the linguistic features, caption length exhibits the largest estimated association (\textsc{wc}, $\mathrm{OR}=1.250$, adjusted $p<.001$). We observe negative associations for \textsc{bigwords} ($\mathrm{OR}=0.877$), \textsc{wps} ($\mathrm{OR}=0.921$), and \textsc{dic} ($\mathrm{OR}=0.900$). None of the four summary dimensions exhibits a statistically significant association. Estimates for the model and domain coefficients are reported in the supplementary material.  

To examine whether the association between popularity and citation persists after accounting for unobserved post characteristics, we estimate Equation~\ref{eq:fixed_effects} across all four presentation conditions. Citation status varies across conditions for $16{,}476$ of the $40{,}288$ query--post--model combinations, which contribute to the estimation. The estimated interaction between popularity and like-count visibility is positive and statistically significant ($\exp(\phi)=1.049$, 95\% CI $[1.032,1.067]$). For a one-SD increase in post popularity within a query, the ratio of citation odds under displayed versus hidden like counts increases by $4.9\%$, holding input position fixed. A one-SD increase in input position, corresponding to a later position in the candidate pool, is associated with $16.4\%$ lower citation odds ($\exp(\beta_{\pos})=0.836$, 95\% CI $[0.828,0.845]$). To further examine the association without changes in input position, we restrict the analysis to C1 and C3. Across the $6{,}945$ query--post--model combinations that contribute to this estimation, we obtain $\exp(\phi)=1.039$ (95\% CI $[1.015,1.062]$). The estimated association therefore persists when we compare the same post at the same input position for the same query and language model, with like-count visibility as the only difference between the two presentation conditions.

\begin{table}[htbp]
\centering
\small
\setlength{\tabcolsep}{16pt}
\begin{tabular}{ll}
\toprule
\textbf{Term} & \textbf{OR [95\% CI]} \\ 
\midrule
\multicolumn{2}{l}{\emph{Popularity slope by condition}} \\
\quad C1 (likes hidden) & 0.998 [0.969, 1.027] \\
\quad C2 (likes hidden) & 0.985 [0.957, 1.013] \\
\quad C3 (likes shown) & \textbf{1.070 [1.038, 1.102]} \\
\quad C4 (likes shown) & \textbf{1.075 [1.038, 1.113]} \\
\midrule 
\multicolumn{2}{l}{\emph{Position and relevance}} \\
\quad Display slot $\zpos$ & \textbf{0.760 [0.744, 0.776]} \\
\quad Relevance $\zrel$ & \textbf{1.312 [1.270, 1.355]} \\
\midrule 
\multicolumn{2}{l}{\emph{Linguistic features}} \\
\quad \textsc{wc} & \textbf{1.250 [1.206, 1.297]}$^{***}$ \\
\quad \textsc{bigwords} & \textbf{0.877 [0.836, 0.920]}$^{***}$ \\
\quad \textsc{wps} & \textbf{0.921 [0.882, 0.962]}$^{***}$ \\
\quad \textsc{dic} & \textbf{0.900 [0.850, 0.954]}$^{***}$ \\
\quad \textsc{analytic} & 1.023 [0.987, 1.060] \\
\quad \textsc{clout} & 0.975 [0.944, 1.007] \\
\quad \textsc{authentic} & 1.025 [0.985, 1.065] \\
\quad \textsc{tone} & 0.996 [0.963, 1.030] \\
\midrule 
\multicolumn{2}{l}{\footnotesize\emph{$^{***}$Adjusted $p<.001$ (Benjamini--Hochberg).}} \\
\bottomrule
\end{tabular}
\caption{Citation odds ratios and 95\% confidence intervals from the model with a separate popularity coefficient for each condition. We report odds ratios per standard deviation. We standardize popularity and retrieval relevance within queries and caption features across the analysis sample. Bold entries indicate intervals that exclude one.}
\label{tab:m1}
\end{table}

\section{Conclusion}
\label{sec:conclusion}
In this study, we examine how the availability of engagement metadata and the ordering of retrieved posts influence citation selection in generative search. By holding the candidate pool fixed across presentation conditions, we distinguish changes in source visibility during answer generation from those introduced during retrieval. Across the four language models and three domains evaluated, we find that displaying like counts under relevance-based ordering systematically favors more popular posts in citation selection, and observe larger changes when we additionally order posts by popularity. After accounting for input position, retrieval relevance, and linguistic characteristics, we observe a positive association between popularity and citation in conditions that display like counts. Our analysis further shows that changes in citation selection favoring more popular posts are accompanied by reductions in the retrieval relevance of newly cited posts. Generative search engines should therefore disclose how they incorporate engagement signals and mitigate their role as proxies for informational value. Our findings highlight the importance of considering citation allocation when evaluating visibility in generative search systems. For platforms, they motivate auditing the influence of engagement metadata and candidate ordering on the distribution of source exposure. For policymakers, they inform broader discussions of transparency and accountability in systems that mediate access to information, particularly regarding the use of engagement signals in generation.  
 
\section{Limitations}
\label{sec:limits}
We measure visibility as whether a source is cited and take no position on whether a cited post supports the sentence it accompanies. Within this scope, we assess the retrieval relevance of cited sources using the similarity scores of the retrieval model. Displayed engagement signals could also draw citations toward posts that fit the surrounding claim poorly, in which case the cost to output quality would exceed the cost we report here. Independent assessments of citation correctness, factual accuracy, and answer quality constitute complementary directions for future research. Our experiments rely on document-conditioned queries, a fixed retrieval configuration, and four open-weight language models across three domains. Further work could examine whether the observed patterns extend to alternative sets of queries, retrieval configurations, and generative search systems.

\section{Reproducibility}
\label{sec:reproduce}
MCL terms do not permit redistribution of post-level data, so we cannot release the corpus, however, researchers may request access through the platform independently. Those terms also require the data to remain within the analysis environment, which is why we evaluate only open-weight models. Prompts, model checkpoints, hyperparameters, query sets, and analysis code are available in the study repository\footnote{\url{https://github.com/HCMI-Lab/engagement-role-generative-search}}.

\bibliography{main}

\end{document}